\documentclass[fleqn,usenatbib]{mnras}

\usepackage{newtxtext,newtxmath}
\providecommand{\gaia}{\textsl{Gaia }}
\providecommand{\gaianospace}{\textit{Gaia}}
\providecommand{\kms}{km$~$s$^{-1}$ }
\providecommand{\kmsnospace}{km$~$s$^{-1}$}

\providecommand{\masyr}{mas$~$yr$^{-1}$ }

\usepackage[T1]{fontenc}

\DeclareRobustCommand{\VAN}[3]{#2}
\let\VANthebibliography\thebibliography
\def\thebibliography{\DeclareRobustCommand{\VAN}[3]{##3}\VANthebibliography}

\usepackage{graphicx}	% Including figure files
\usepackage{amsmath}	% Advanced maths commands
\usepackage{xcolor}
\usepackage{color}

\title[LMC circular velocity, mass, and DM fraction]{The circular velocity, enclosed mass, and dark matter fraction of the LMC}

\author[Horta \& Jim\'enez-Arranz]{
Danny Horta,$^{1}$\thanks{E-mail: dhorta@roe.ac.uk}\thanks{\protect\label{cofirst}Co-first author}
and \'Oscar Jim\'enez-Arranz$^{2}$${\hyperref[cofirst]{\dagger}}$
\\
$^{1}$Institute for Astronomy, University of Edinburgh, Royal Observatory, Blackford Hill, Edinburgh EH9 3HJ, UK\\
$^{2}$Lund Observatory, Division of Astrophysics, Department of Physics, Lund University, Box 43, SE-22100, Lund, Sweden
}

\date{Accepted XXX. Received YYY; in original form ZZZ}

\pubyear{\the\year{}}

\begin{document}
\label{firstpage}
\pagerange{\pageref{firstpage}--\pageref{lastpage}}
\maketitle

\begin{abstract}
Using in-plane velocities for $>200,000$ LMC stars determined from exquisite \gaia DR4 astrometry, we determine the circular velocity profile, enclosed mass, and dark matter fraction within a $7$ kpc de-projected radius. To do so, we fit the density profile of the LMC disc using an exponential profile with a scale radius of $R_d=1.40\pm0.01$ kpc accounting for the \gaia spatial selection function; we then use this density profile measurement to determine the circular velocity profile under the assumptions of axisymmetry and equilibrium. To test the robustness of our method, we apply our method to a range of $N$-body numerical simulations of LMC-like systems in the KRATOS suite, finding that we can accurately determine $v_c$ within a $\lesssim10\%$ systematic uncertainty. From the circular velocity values, we also determine measurements of the radial acceleration, in-plane orbital frequencies, and kinematic shear and vorticity in the LMC disc across radius. Overall, we find that the mass distribution within $R'\lesssim3.5$ kpc (at approximately $\sim2.5\,R_d$) is baryon dominated, and beyond this radius, becomes dark matter dominated; at $R'=7$ kpc, the mass of the LMC is $\approx3/4$ comprised of dark matter.
\end{abstract}

\begin{keywords}
Magellanic Clouds -- galaxies: kinematics and dynamics -- galaxies: Local Group 
\end{keywords}

%%%%%%%%%%%%%%%%%%%%%%%%%%%%%%%%%%%%%%%%%%%%%%%%%%

%%%%%%%%%%%%%%%%% BODY OF PAPER %%%%%%%%%%%%%%%%%%

\section{Introduction}

The LMC is the closest and most massive satellite galaxy of the Milky Way (MW). Defined as a disc dwarf galaxy with a bar and spiral arm(s) \citep{deVaucouleurs1955}, it sits at an approximate distance of $\approx50$ kpc from our Galaxy \citep{pietrzynski19}. Thanks to the advent of \textsl{Gaia} \citep{gaiadr2mission,gaiadr3summary,GaiaDR42026} and large-scale stellar surveys (e.g., \textsl{MCPS}: \citealp{Zaritsky2004};  \textsl{MAPS}: \citealp{Majewski2009}; \textsl{OGLE}: \citealp{Wyrzykowski2011}; \textsl{STEP}: \citealp{Ripepi2014}; \textsl{SMASH}: \citealp{Nidever2017}; \textsl{APOGEE}: \citealp{majewski17}; \textsl{VISCACHA}: \citealp{maia19}; \textsl{MagES}: \citealp{Cullinane2020}; \textsl{DELVE}: \citealp{Drlica2021}; \textsl{Magellanic Genesis}: \citealp{Nidever2026}), we have now collected precise photometric, astrometric, and spectroscopic measurements for vast samples of LMC stars; these data enable the LMC to become a unique laboratory for studying resolved galaxy formation physics in extra-Galactic systems in a level of detail once only afforded in the MW.

A key property of the LMC (and galaxies at large) to understand is its present day structure. The observed structure of the LMC is a result of the interactions and assembly of its constituent stars, gas, and dark matter. As we only observe the LMC at (effectively) a single snapshot in time, we must turn this frozen image of stellar and gas kinematics into inferences about its formation and evolution, and by default more broadly galaxy formation and dark matter; to do so, the study of galactic dynamics relies on theoretical frameworks built on statistical physics to transform kinematic measurements into an understanding of its orbital structure and mass distribution \citep{binney-tremaine08}. Building on previous works \citep[e.g.,][]{Elmegreen1980, Gallagher1984, Bothun1988, vandermarel01,vdm02,Olsen2002, nikolaev04,kallivayalil06lmc,Kallivayalil2013,vandermarel&kallivayalil2014,Yozin2014}, the data from \textsl{Gaia} and other large-scale survey programmes have enabled a detailed characterisation of the LMC's internal kinematics \citep[e.g.,][]{Zivick2019,wan20, luri20, Cullinane2022a, Cullinane2022b, jimenez-arranz23a, dhanush2024,jimenez-arranz24a, jimenez-arranz25a, araya25, Oden2026, scholch26, OJA2026}, helping place constraints on its orbital structure and evolution.

Perhaps the most important measurement of galaxies is the circular velocity curve \citep[$v_c$: e.g.,][]{Rubin1970, Bosma1978, Blitz1979,Rubin1980,Bovy2012,Eilers2019}. This is because using $v_c$ one can determine the total mass distribution $v_c^2 = \frac{M(<R)G}{R}$. Moreover, from $v_c$ measurements, under certain assumptions it is possible to determine many key dynamical properties of a system, such as the radial acceleration profile and in-plane orbital frequencies. Furthermore, if the total mass in stars and gas is known, the measurements of the circular velocity curve also enable a measurement of the amount of dark matter. 

In the LMC, several measurements of the circular velocity curve have been performed using different tracers \citep[e.g.,][]{Kim1998,Alves_2000,vdm02, vandermarel&kallivayalil2014, Vasiliev2018,kacharov24}, albeit always with small or spatially limited samples. In this work, we exploit the exquisite data delivered by \textsl{Gaia} DR4 using the LMC membership criteria established by \citet{jimenez-arranz23a,OJA2026} to measure the circular velocity curve from galactic dynamics first principles by modelling the density profile of the LMC's stellar disc. We then use this circular velocity profile to estimate the total enclosed mass in the LMC; we also subtract estimates of the total stellar and gas mass as a function of radius to determine the total amount of enclosed dark matter mass in the LMC.

More specifically, this article is structured as follows: in Section~\ref{sec:data} we describe the \textsl{Gaia} DR4 data used. In Section~\ref{sec:dens_modelling} we describe the density modelling procedure we conduct, including how we account for the spatial selection function when modelling the sample of LMC stars with $v_{\rm LOS}$ measurements. Section~\ref{sec:results} presents our results, which we then discuss in Section~\ref{sec:discussion}. We close by presenting our conclusions in Section~\ref{sec:conclusions}.

\section{Data}
\label{sec:data}

We use the clean \gaia DR4 LMC sample presented by \citet{OJA2026}, which contains $14,013,185$ stars selected using an updated neural-net classifier from \citet{jimenez-arranz23b}. Of these, $205,879$ have measured line-of-sight velocities\footnote{Initially it is $209,766$ stars, but we remove $3,887$ stars with $v_{\mathrm{LOS}}<125$ km s$^{-1}$ as these are likely MW contamination (see Appendix B in \citealt{OJA2026}).}, which is the sample we model in this work; this sample is available online at the \gaia Archive in the table \texttt{lmc$_{\_}$smc$_{\_}$members}\footnote{We warn the reader that the columns \texttt{vx\_prime\_vlos} and \texttt{vz\_prime\_vlos} are affected by a known issue; see \url{https://www.cosmos.esa.int/web/gaia/dr4-known-issues\#PVPlmc_smc_incorrect_missing_values}.}. 

\begin{figure}
    \centering
    \includegraphics[width=1\columnwidth]{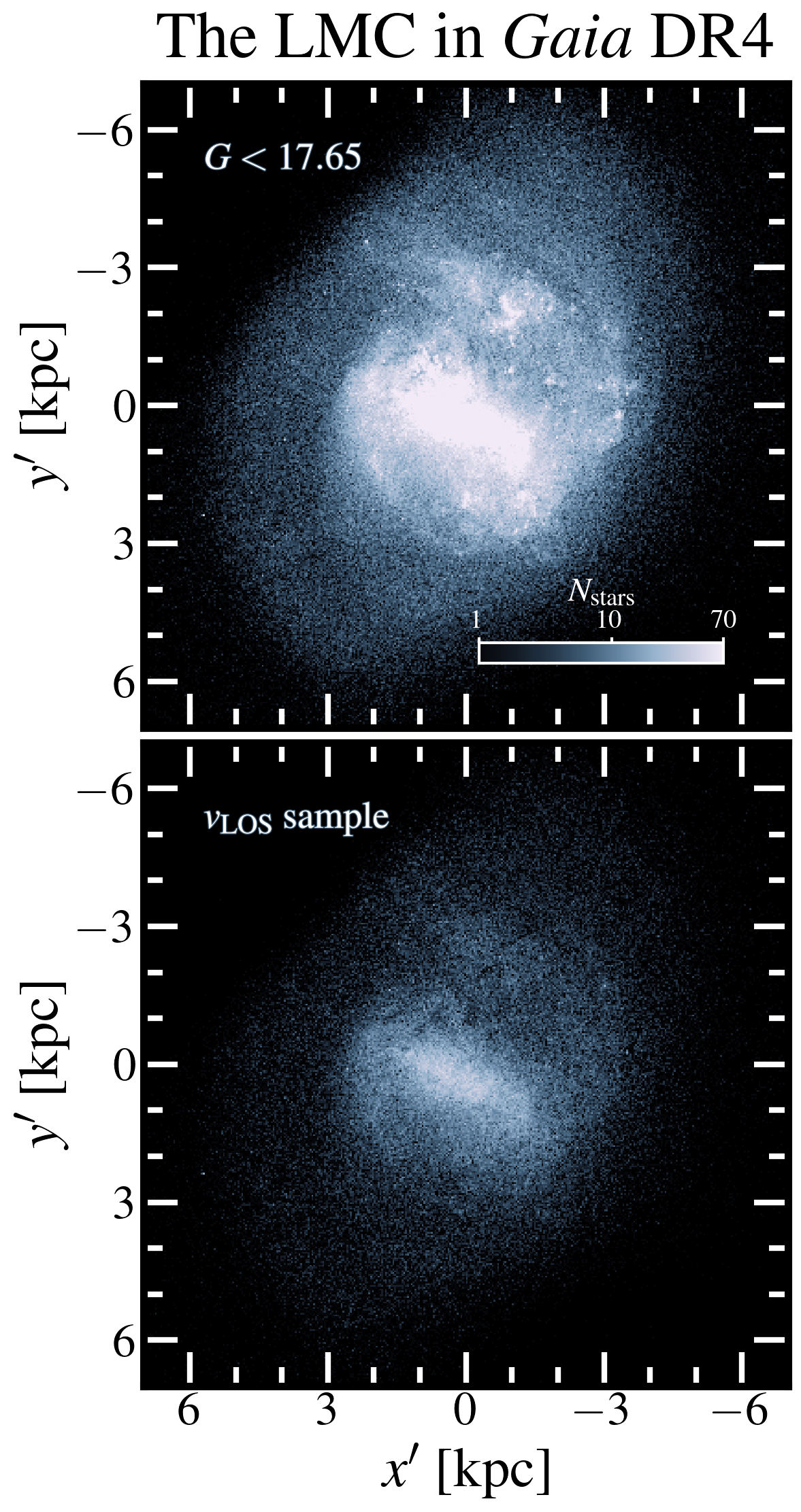}
    \caption{\textbf{The LMC in \gaia DR4}. Stellar 2D density distributions of the complete ($G<17.65$) LMC \gaia DR4 sample ($905,086$ stars; top panel) and LMC line-of-sight velocity sample we model in this work ($205,908$ stars; bottom panel). All maps are shown in the LMC in-plane $(x', y')$ Cartesian coordinate system. To mimic how the LMC is seen in the sky, the plotted data has both axes inverted.}
    \label{fig:data}
\end{figure}

For this sample, we use the sky positions, proper motions, line-of-sight velocities, $G$-band magnitudes, and colours (i.e., $BP-RP$) delivered by \gaia DR4; the typical $v_{\mathrm{LOS}}$ and proper motion uncertainty from \gaia DR4 is $0.015$ \masyr and $5.8$ \kms ($0.025$ \masyr at the LMC distance), respectively. For stars with $G<17.65$, the LMC sample in \gaia DR4 is complete \citep[see Fig~9 in][]{Frankel2025}. We refer the reader to \citet{OJA2026} for a detailed description of the LMC sample selection in \gaia DR4. The \gaia DR4 LMC sample and the final sample with line-of-sight velocities we use to perform the kinematic decomposition are shown in Fig~\ref{fig:data}. 

\subsection{Determining in-plane kinematics}

The LMC internal positions $(x',y')$ and velocities $(v_{x'},v_{y'},v_{z'})$ are obtained using the formulism in \citet[][see their Appendix C for details]{OJA2026}. These quantities were derived by applying the coordinate transformation of \citet{vandermarel01,vdm02} to express the \gaia observables in the LMC disc reference frame. The de-projection assumes that all stars lie in the $z'=0$ plane. Following \citet[][]{OJA2026} (see their section~4.2 and Table~4), we adopt an inclination of $i = 28.5^{+5.7}_{-2.8}\,^\circ$, an orientation angle of $\Theta = 138^{+7}_{-7}\,^\circ$\footnote{$\Theta=\Omega-180$ degrees, where $\Omega$ is defined as the angle in \citet{helmi18, luri20, OJA2026}. However, $\Omega$ in this work is used to indicate the azimuthal frequency.}, and an LMC centre at $(\alpha_0,\delta_0) = (80.98^{+0.33}_{-0.07},-69.30^{+0.04}_{-0.14})\,^\circ$. We also adopt their systemic proper motion of $(\mu_{\alpha*,0},\mu_{\delta,0}) = (1.843^{+0.006}_{-0.002},0.347^{+0.015}_{-0.004})$ \masyr and a line-of-sight velocity of $v_{\mathrm{LOS},0}=266^{+1}_{-0}$ \kmsnospace. We then convert the in-plane Cartesian velocities $(v_{x'},v_{y'},v_{z'})$ into cylindrical components. Finally, in order to account for the uncertainties in the 5D phase-space observables, we run a Monte Carlo sampling including the \gaia errors and correlation coefficients; specifically, we sample the 5D observables ($\alpha$, $\delta$, $\mu_{\alpha}$, $\mu_{\delta}$, $v_{\mathrm{LOS}}$) $1,000$ times and compute in-plane (de-projected) Cartesian positions and velocities. We then take the [$16, 50,84$] percentiles of the posterior samples as our median and uncertainty value.

\section{The surface stellar density of the LMC}
\label{sec:dens_modelling}

\subsection{Exponential density profile}

We measure the surface density profile of the LMC disc using an exponential profile \citep{Freeman1970}. We assume that the LMC disc is flat and that its (untruncated) surface density follows
\begin{equation}
    \label{eq:dens_disc}
    \Sigma(R') = \exp\!\left(-\frac{R'}{R_d}\right),
\end{equation}
where $R_d$ is the scale radius and $R'$ is the elliptical radius in the (LMC) plane on the sky,
\begin{equation}
    R'=\sqrt{x_{c}'^2 + (y_{c}'/q)^2},
\end{equation}
with $q$ the (projected) axis ratio. Here, $x_{c}'$ and $y_{c}'$ are the shifted and rotated LMC-centred Cartesian coordinates,
\begin{equation}
\begin{aligned}
    x_{c}' = (x'-x'_0)\cos\phi + (y'-y'_0)\sin\phi, \\
    y_{c}' = -(x'-x'_0)\sin\phi + (y'-y'_0)\cos\phi, 
\end{aligned}
\end{equation}
where $(x'_0,y'_0)$ is the centroid for the de-projected $(x',y')$ coordinates, and $\phi$ is the position angle of the major axis, measured counter-clockwise from the $x'$ axis (i.e., specifically, from $-\pi/2$ to $\pi/2$)\footnote{On a clock, this would go from $6$ o'clock to $12$ o'clock counter-clockwise.}. Throughout, $R'$ is expressed in kpc, and $\Sigma$ is evaluated at the sky position $(x',y')$ through the transformation above. Moreover, since we normalize the model density over the fitting domain, $\Lambda$, and aim to determine only the slope of the distribution, we do not require to fit for the amplitude parameter $\Sigma_0$.

In summary, the exponential disc profile we use includes five free parameters (namely, $\boldsymbol{\theta} = [x'_0, y'_0, R_d, q, \phi]$), that we set out to optimise using a Bayesian framework. 

% Note that $\Sigma$ is defined with unit central amplitude: it is normalised numerically over the survey footprint in the likelihood (see below), so the overall amplitude (i.e., $\Sigma_0$) cancels and is not a free parameter.

\subsection{Accounting for the \gaia selection function}
\label{sec:selection_function}
As shown in \citet[][]{Frankel2025} using \gaia DR3 data, the LMC is complete for stars with $G<17.65$. Interestingly, this is the $G$-band magnitude limit for LMC stars in \gaia DR4 with line-of-sight velocities (Jiménez-Arranz $\&$ Horta, 2027). Thus, in order to assess the selection function of stars with $v_{\mathrm{LOS}}$ measurements, that we use for measuring the circular velocity curve of the LMC, we need to decipher the fraction of stars in \gaia DR4 at a given (de-projected) position in the sky, in a given bin of magnitude, and in a given bin of colour that have a $v_{\mathrm{LOS}}$ measurement and take the ratio with the total number of stars in \gaianospace. In other words, we seek to determine the selection function, $S(x',y',G,BP-RP)$, that depends on (de-projected) position, magnitude, and colour, to correct the observed distribution of stars with $v_{\mathrm{LOS}}$ measurements, $\nu_{v_{\mathrm{LOS}}}(x',y',G,BP-RP)$, to the true number density of stars, $\rho(x',y',G,BP-RP)$\footnote{As we do not have accurate individual stellar distances and assume that all stars lie on the same plane at approximately the same distance, we do not include distance as a parameter in the selection function.}. 

In principle, one could bin the sky into small pixels, each divided into bins of magnitude and colour, and from that take the fraction of stars with $v_{\mathrm{LOS}}$ measurements to the full sample of stars; in practice, it is more robust to develop a forward model that is able to smoothly map this fraction across observables. Ideally, we would take advantage of the \texttt{gaiaunlimited} selection function code \citep{Cantat2023}, but this is not currently available for \gaia DR4. Therefore, for this work, we develop a forward model using a Histogram-based Gradient Boosting Classification Tree, which classifies the likelihood of finding a star with a $v_{\mathrm{LOS}}$ measurement given the following set of observables: $\mathcal{O}(x',y',G,BP-RP$). We assume that the selection function only depends on sky position, magnitude, and colour of stars, and that magnitudes and colours of stars in the LMC are minimally affected by dust extinction. We choose to use a gradient boosted classification trees since these types of models can map non-smooth parametric functions well, learning cliffs and interactions between the observable properties modelled automatically. Furthermore, gradient boosted classification trees can handle missing values natively, and execute rapidly on large data sets. 

We implement this ``in-house'' LMC selection function using \textsc{scikit-learn}'s \texttt{HistGradientBoostingClassifier} method, setting the following hyperparameters: \texttt{max$_{-}$depth $=5$}; \texttt{learning$_{-}$rate $=0.05$}; \texttt{max$_{-}$iter $=500$}; \texttt{l2$_{-}$regularisation $=1$}, and pixelating the ($x',y'$) plane into $0.2$ kpc tiles. To ensure that we do not use the same stars during training and execution, or that we do not use neighbouring stars that could share crowding or scanning conditions, we split our sample into five $K$-fold spatial block samples. In doing so, during each $K$-fold, we are able to estimate the value of $S$ using four fifths of the data; more importantly, we are able to infer $S$ for every star without using it during model training.

Our selection function model outputs a predicted probability (namely, a number between $0$ and $1$) for every star that corresponds to $S$, and indicates the probability of a star with a given magnitude, colour, and (de-projected) position on the sky to have a $v_{\mathrm{LOS}}$ measurement; it does not imply that a particular star has or has not a $v_{\mathrm{LOS}}$ measurement, but rather the probability for that type of star to have a $v_{\mathrm{LOS}}$ measurement. The sum of $S$ for a group of stars yields the expected number of stars with $v_{\mathrm{LOS}}$ measurements in that group. 

The observed density of stars with $v_\mathrm{LOS}$ is related to the true stellar density by
\begin{equation}
\label{eq:nu}
    \nu_{v_\mathrm{LOS}}(x',y',G,BP\!-\!RP) = \rho(x',y',G,BP\!-\!RP)\,S(x',y',G,BP\!-\!RP).
\end{equation}

Since our spatial model describes the on-sky distribution of stars, we marginalise $S$ over magnitude and colour to obtain an effective selection function,
\begin{multline}
        \label{eq:Seff}
    S_\mathrm{eff}(x',y') = \iint S(x',y',G,BP\!-\!RP) \times \\ \mathcal{C}(G,BP\!-\!RP\mid x',y')\,\mathrm{d}G\,\mathrm{d}(BP\!-\!RP),
\end{multline}
where $\mathcal{C}(G,BP\!-\!RP\mid x',y')$ is the empirical colour--magnitude distribution of \gaia stars at position $(x',y')$, normalised to integrate to unity, so that $S_\mathrm{eff}$ is the expected fraction of stars at that position with a $v_\mathrm{LOS}$ measurement. 

In Appendix~\ref{app_selectionfunction}, we present the results of our selection function method, including some additional tests performed to ensure our model is robust and accurately accounts for \gaianospace's selection function.

\subsection{Modelling implementation}
\label{sec:optimisation}

We model the observed spatial distribution of stars with $v_{\mathrm{LOS}}$ measurements as an inhomogeneous Poisson point process. Because we normalise the predicted density over the fitting domain, $\Lambda$, and do not fit for the central amplitude $\Sigma_0$, the probability of observing a star at position $(x',y')$ given the model parameters $\boldsymbol{\theta} = [x'_0, y'_0, R_d, q, \phi]$ is
\begin{equation}
    p(x', y' \mid \boldsymbol{\theta}) = \frac{\Sigma(x', y' \mid \boldsymbol{\theta})\,S_{\mathrm{eff}}(x', y')}{\iint_{\Lambda} \Sigma(\tilde{x}', \tilde{y}' \mid \boldsymbol{\theta})\,S_{\mathrm{eff}}(\tilde{x}', \tilde{y}')\,\mathrm{d}\tilde{x}'\,\mathrm{d}\tilde{y}'}.
\end{equation}
For a sample of $N$ stars at positions $\{(x'_i, y'_i)\}_{i=1}^{N}$, the log-likelihood is therefore
\begin{multline}
        \ln \mathcal{L}(\boldsymbol{\theta}) = \sum_{i=1}^{N} \ln \Sigma(x'_i, y'_i \mid \boldsymbol{\theta}) \\ - N \ln \left( \iint_{\Lambda} \Sigma(x', y' \mid \boldsymbol{\theta})\,S_{\mathrm{eff}}(x', y')\,\mathrm{d}x'\,\mathrm{d}y' \right) + Q,
\end{multline}
where $Q$ is a constant that absorbs the parameter-independent $\sum_{i=1}^N \ln S_{\mathrm{eff}}(x'_i, y'_i)$ term.

We fit the exponential disc profile to our LMC star counts within a projected galactocentric radius of $R'\leq7$ kpc accounting for the selection function by optimising this model under a Bayesian inference framework. Specifically, we infer the posterior distribution of $\boldsymbol{\theta}$ using \texttt{JAX} \citep{jax2018github}, \texttt{NumPyro} \citep{Numpyro}, and the gradient-based No-U-Turn Sampler (NUTS; \citealp{NUTS}). We run four chains, each with \texttt{num\_warmup}$=1,000$ warm-up steps and \texttt{num\_samples}$=2,000$ post-warm-up samples. We adopt uniform priors on all parameters: $R_d\sim\mathcal{U}(0.1,6.0)$ kpc, $(x_0,y_0)\sim\mathcal{U}(-1,1)$ kpc, $q\sim\mathcal{U}(0.01,1)$, and $\phi\sim\mathcal{U}(-\pi/2,\pi/2)$.

% $\bar{v}_\phi (R_i) = \frac{\sum_{i} w_i v_{\phi,i}}{\sum_{i} w_i}$; $\sigma_{vR}^2 (R_i) = \frac{\sum_{i} w_i \left(v_{R,i} - \bar{v}_R\right)^2}{\sum_{i} w_i}$

\subsection{The LMC's disc exponential profile and scale length}
\label{sec:disc_fit}

Table~\ref{tab:structural_fits} contains a summary of the resulting posterior values of the model parameters when modelling the LMC $v_{\mathrm{LOS}}$ sample accounting for the selection function (see Section~\ref{sec:selection_function}). After running the optimisation using this set up (see Section~\ref{sec:optimisation}), we find $\hat{R}\simeq1$ for all parameters, confirming that the chains have converged.

\begingroup
\setlength{\tabcolsep}{20pt}
\begin{table}
\caption{Posterior medians and uncertainty for the optimised model parameters. Here, we have inflated the uncertainty (i.e., the [$16,84$] percentile intervals) by $0.01$.}
\centering
\small
\begin{tabular}{ccc}
\hline
\hline
Parameter & Inferred value & Units\\
\hline
 $x'_0$  & $-0.01_{-0.01}^{+0.01}$ &kpc\\[0.15cm]
 $y'_0$ & $0.12_{-0.01}^{+0.01}$ &kpc\\[0.15cm]
 $R_{\rm d}$ & $1.40_{-0.01}^{+0.01}$ &kpc\\[0.15cm]
 $q$ & $0.87_{-0.01}^{+0.01}$ &\\[0.15cm]
 $\phi$ & $71.10_{-0.58}^{+0.59}$&degrees\\
\hline
\hline
\end{tabular}
\label{tab:structural_fits}
\end{table}
\endgroup

\begin{figure*}
    \centering
    \includegraphics[width=0.8\textwidth]{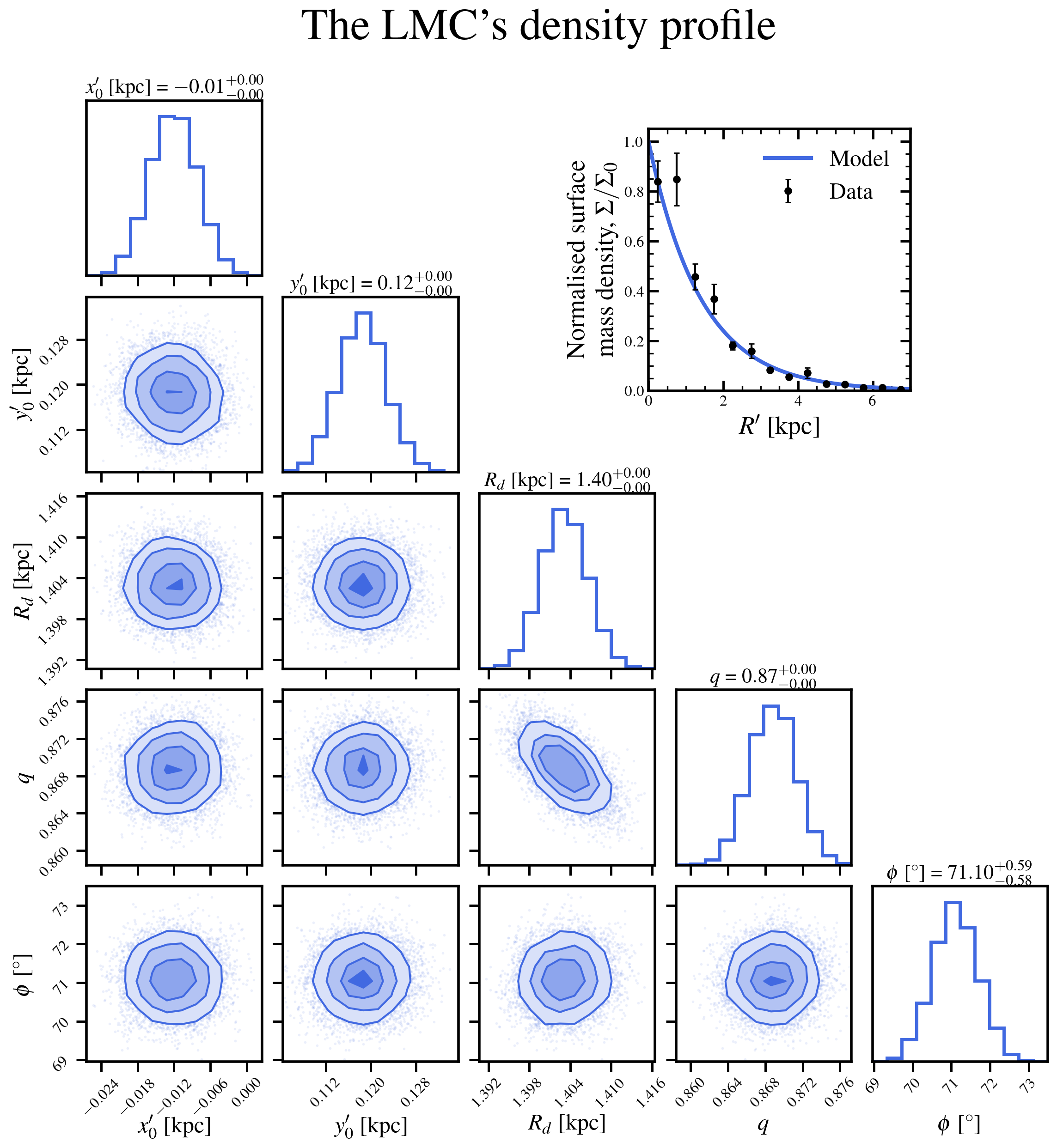}
    \caption{\textbf{Model fit and posterior samples of the LMC disc density modelling.} \textit{Top right}: resulting exponential density fit (blue line) to the LMC data (black points); the exponential model we fit is a good description of the data. \textit{Bottom left}: corner plot computed using the \texttt{corner} package \citep{DFM2016} for the posterior MCMC samples from our LMC exponential disc density fit.}
    \label{fig:corner}
\end{figure*}

The posteriors of our model parameters are well-behaved and do not pile-up against their prior bounds (Fig~\ref{fig:corner}). The resulting centroid values obtained are $x'_0 = -0.01\pm0.01$ kpc and $y'_0 = 0.12\pm0.01$ kpc, respectively. The small values of ($x'_0,y'_0$) imply that we know well the centre of mass of the LMC. The resulting scale radius value we obtain is $R_d=1.40\pm0.01$ kpc. The flattening parameter we determine is $q=0.87\pm0.01$ and not $1$, implying that the LMC has a flattened profile in the $y'$ direction. Lastly, the rotation angle we determine is $\phi\approx71^{\circ}$ (defined as an angle on a clock going anti-clockwise from $6$ o'clock); this number aligns with the inclined distribution of the LMC in Fig~\ref{fig:data}.

Furthermore, in Fig~\ref{fig:corner} we inset a panel to show the central-normalised surface mass density profile ($\Sigma/\Sigma_0$) obtained when using these best fitting parameters for an exponential disc profile; to get the full surface mass density, one would multiply this curve by $\Sigma_0$. Our results illustrate that the exponential profile is a good fit to the data.

\section{Inferring the circular velocity and enclosed mass of the LMC}
\label{sec:results}

\subsection{Modelling assumptions}
\label{sec:modelling_assumptions_equations}
We set out to measure the circular velocity curve and total enclosed mass of the inner ($R'<7$ kpc) regions of the LMC by applying the Jeans equation for an axisymmetric system using the mean velocity, velocity dispersion, and exponential profile values of its stars. To do so, we rely on a set of assumptions that we describe in the following.
\begin{description}
    \item[\textit{Axisymmetry, steady state, and separable potential.}] The gravitational potential that the stars orbit in is axisymmetric and smooth (in such that $\partial/\partial\phi=0$ and $\partial/\partial\,t=0$), and is separable in the radial and vertical dimensions (namely, $\Phi(R,z) = \Phi(R) + \Phi(z)$). This is of course an incorrect assumption, given that the LMC has a prominent bar and spiral arm(s), and that it has suffered a significant level of disequilibrium due to interactions with the MW or SMC. However, as we will show in Section~\ref{sec:kratos}, when testing our modelling approach on LMC-like galaxies, that include prominent bars and high levels of dynamical disequilibrium, we are still able to robustly recover the circular velocity curve to a reasonable level of accuracy. Moreover, this is a common assumption made in the literature \citep[e.g.,][]{vdm02, vandermarel&kallivayalil2014, Vasiliev2018, kacharov24}.
    \item[\textit{LMC stars lie in a thin sheet that is symmetric around the midplane.}] We assume that the distribution of stars in the LMC can be de-projected into a 2D cartesian coordinate reference frame that assumes all stars are at roughly the same distance and lie in a $z'=0$ sheet that is symmetric around the midplane (i.e., $\partial\,\nu/\partial\,z=0$); this assumption also implies that the velocity ellipsoid is aligned with the direction of motion in the cylindrical coordinate system (i.e., there is negligible tilt). For the inner $\approx7$ kpc of the LMC, these appear to be reasonable assumptions \citep{Oden2026}. 
    \item[\textit{Negligible kinematic measurement uncertainties.}] When fitting our model to LMC \gaia data, we divide the data into bins of de-projected coordinates; we assume that our measurements of the mean velocity and velocity dispersions for stars in our sample are more precise than the Poisson error or scatter per bin.
    \item[\textit{Representative sample of LMC stars.}] We assume that the stars for which we have a $v_{\mathrm{LOS}}$ measurement are a representative sample of the global underlying population, and that the kinematics of these stars are not biased in any particular way. 
\end{description}

Under the above assumptions, the Jeans equation \citep{Jeans1902} for an axisymmetric system tells us that the circular velocity curve, $v_c(R)$, can be written as
\begin{equation}
\label{eq:circvel_1}
    v_c^2(R') = \bar{v_\phi}^2 - \sigma_{v_R}^2 \Bigg(\frac{\partial\,\ln\,\nu}{\partial\,\ln\,R'} + \frac{\partial\,\ln\,\sigma_{v_{R}}^2}{\partial\,\ln\,R'} + 1 - \frac{\sigma_{v_\phi}^2}{\sigma_{v_R}^2}\Bigg),
\end{equation}
where,  $\bar{v_\phi}$, $\sigma_{v_\phi}$, and $\sigma_{v_R}$ are the in-plane de-projected mean azimuthal velocity, azimuthal velocity dispersion, and radial velocity dispersion of stars at a given radius $R'$, respectively. Here, $\bar{v_\phi}^2$ corresponds to the average azimuthal velocity of stars, whereas the term in brackets is the correction to account for asymmetric drift.

If the LMC is well described by an exponential profile as a function of de-projected radius $R'$ (as shown in Section~\ref{sec:dens_modelling}), we can assume that the derivative of the log-stellar density with respect to radius, $\frac{\partial\,\ln\,\nu}{\partial\,R'}$, is equal to one over the scale radius, $-\frac{1}{R_d}$, such that
\begin{equation}
\label{eq:disc_assumption}
    \frac{\partial\,\ln\,\nu}{\partial\,\ln\,R'} = R'\frac{\partial\,\ln\,\nu}{\partial\,R'} = -\frac{R'}{R_d}.
\end{equation}

Applying Eq~\ref{eq:disc_assumption} to Eq~\ref{eq:circvel_1} yields
\begin{equation}
\label{eq:circvel_2}
        v_c^2(R') = \bar{v_\phi}^2 + \sigma_{v_R}^2 \Bigg(\frac{R'}{R_d} - \frac{\partial\,\ln\,\sigma_{v_{R}}^2}{\partial\,\ln\,R'} - 1 + \frac{\sigma_{v_\phi}^2}{\sigma_{v_R}^2}\Bigg).
\end{equation}

Furthermore, once $v_c(R')$ is determined, under our initial assumptions there are several key dynamical measurements that can be determined for the LMC. The first is the radial acceleration profile ($a_{R} = \frac{\partial\,\Phi}{\partial\,R'}$), that can be calculated via
\begin{equation}
    \label{eq:acceleration}
    a_R (R') = \frac{v_c^2(R')}{R'}.
\end{equation}

The second is the total enclosed mass
\begin{equation}
    \label{eq:mass}
    M(<R') = \frac{v_c^2R'}{G},
\end{equation}
where $G$ is the gravitational constant equal to $6.6743\times10^{-11}$ m$^3$ kg$^{-1}$s$^{-2}$.

The third is the azimuthal, $\Omega$, and radial, $\kappa$, frequencies, computed as $\Omega=v_c/R'$ and 
\begin{equation}
    \label{eq:kappa}
    \kappa^2(R') = \Bigg(R'\frac{d\Omega^2}{dR} + 4\Omega^2 \Bigg),
\end{equation}
respectively. The determination of the radial and azimuthal frequencies also enables measurements of the shear and vorticity of the LMC disc via the Oort constants $A$ and $B$ \citep{Oort1927a}, since 
\begin{align}
\label{eq:oort}
    A = -\frac{\kappa^2}{4\Omega} + \Omega \\
    B = -\frac{\kappa^2}{4\Omega}. \quad
\end{align}

In summary, with measurements of the exponential profile and in-plane velocity moments, under strong assumptions it is possible to determine key structural parameters of the LMC. However, before applying this method to the \gaia data, in the following Section we set out to test the robustness of this method by applying it on controlled $N$-body simulations of LMC-like systems.

\subsection{Verification of our method on the KRATOS simulations}
\label{sec:kratos}

In this paper, we aim to measure the circular velocity curve of the LMC, and from that infer the total enclosed mass and other dynamical quantities by applying the Jeans equation for an axisymmetric system using the mean velocity, velocity dispersion, and scale radius values of the LMC. However, the LMC is known to be a system in substantial dynamical disequilibrium \citep[e.g.,][]{Choi2018,jimenez-arranz23a, jimenez-arranz25a,Oden2026}, and is known to host a prominent bar at its centre \citep[e.g.,][]{devacouleurs-freeman72, vandermarel01, Subramaniam_2009}. Therefore, the assumptions of axisymmetry and equilibrium required by the Jeans model are obviously wrong. However, toward the inner regions of the LMC, where we model its exponential profile, this approximation is less incorrect. To test the reliability of our method and to assess the possible bias in our circular velocity and enclosed mass measurements, in this Section we set out to test our Jeans formulism on controlled $N$-body simulations of LMC-like galaxies using the KRATOS simulations \citep{jimenez-arranz24b}.

KRATOS is a large suite of $28$ pure $N$-body simulations of isolated and interacting LMC-like galaxies that provide the ideal laboratory to test our method. Specifically, the $28$ KRATOS simulations comprise different configurations and runs with different initial conditions aimed at obtaining a diverse set of possible LMC-like galaxies, broadly classified into: (1) a control model of an isolated LMC-like galaxy; (2) a model that contains the interaction with an SMC-mass galaxy, and; (3) the most realistic configuration, where both an SMC-mass and MW-mass galaxies may interact with the LMC-like galaxy. All of the $28$ simulations are performed using the same stellar and dark matter particle resolution. For further details, we refer the reader to \citet{jimenez-arranz24b}.

\begin{figure}
    \centering
    \includegraphics[width=\columnwidth]{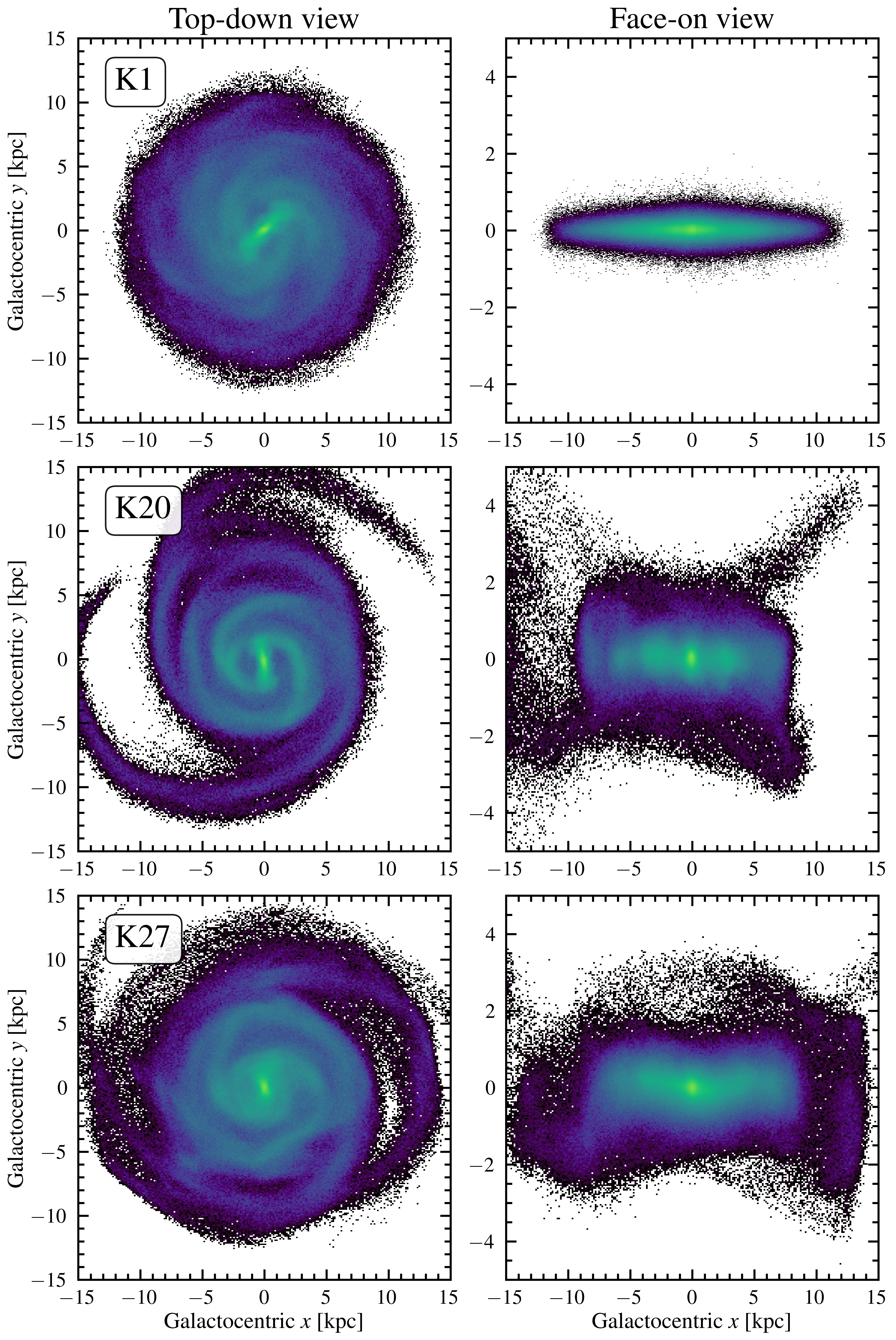}
    \caption{\textbf{Positions of the star particles in LMC-like galaxies from the KRATOS simulations we use to test our method}. \textit{Left}: top-down view. \textit{Right}: face-on view. We randomly chose these three simulations to include different LMC-like systems with different levels of dynamical disequilibrium.}
    \label{fig:kratos-xyz}
\end{figure}

For the purposes of our test, we take three of the $28$ simulations, and pick K1, K20, and K27, since their morphology at $z=0$ most closely resembles that of the real LMC (see Fig\,3 from \citealt{jimenez-arranz24b}). Of these, K1 is a fiducial LMC, and is a system in pure isolation; K20 is a simulation with an interacting SMC companion; K27 is a simulation with an SMC companion and includes the dynamical effects of an interacting MW halo. Therefore, by choosing K1, K20, and K27 we are testing our method in all three main configurations in the KRATOS simulations; furthermore, including K20 and K27 in our tests also allows us to assess systems that we know are in dynamical disequilibrium at $z=0$ (more analogous to the LMC). The distribution of the star particles of these three simulations is shown from a face-on and top-down view in Fig~\ref{fig:kratos-xyz}.

To the star particle data in K1, K20, and K27 within $R'<8$ kpc, we fit an exponential profile using the same formulism as Equation~\ref{eq:dens_disc}. Since we have the full density distribution of star particles in the simulations, and these are already centred and aligned with the angular momentum vector of the disc, we fit the disc density without including an exponential cutoff, a centroid ($x_0'$, $y_0'$) or rotational angle; we also do not include a $q$ parameter, since we only aim to estimate the scale radius $R_d$ and the discs of these galaxies appear largely circular. Our resulting best fit models yield the following scale radius values: $R_{d,K1} = 2.41$ kpc, $R_{d,K20} = 2.47$ kpc, and $R_{d,K27} = 2.25$ kpc.

\begin{figure*}
    \centering
    \includegraphics[width=\textwidth]{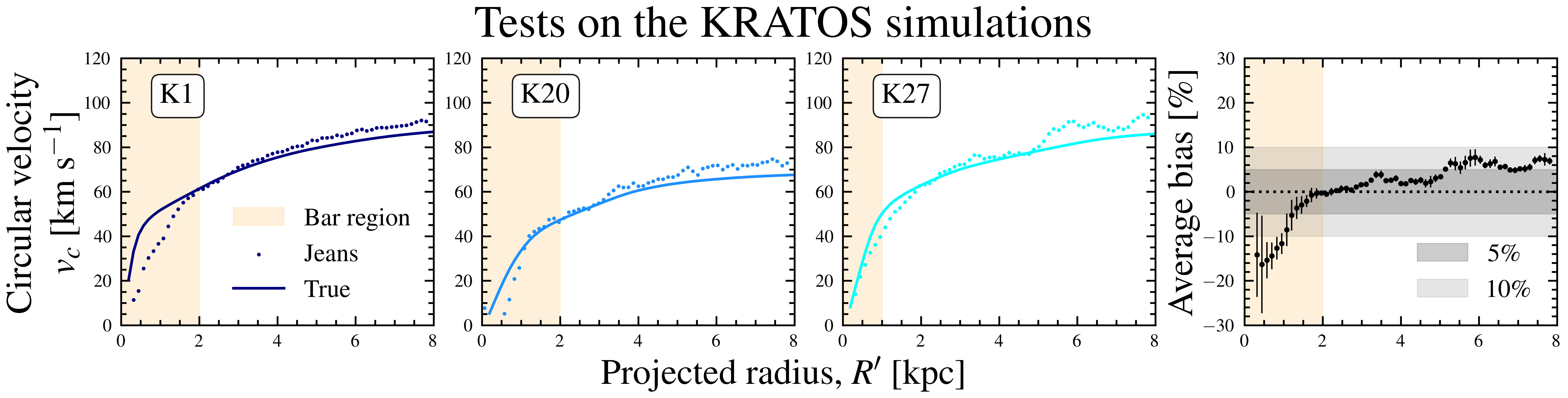}
    \caption{\textbf{Comparison of $v_c$ measurements using our method against ground truth in the KRATOS simulations}. The left three panels depict the measured (scatter points) and true (line) values of $v_c$ in the K1, K20, and K27 simulations; in each of these panels, we have highlighted the approximate radius with bar presence. The right panel shows the average bias in the $v_c$ estimate across all three simulations, where the dark(light) shaded regions highlight the $5\%$($10\%$) range. Overall, our method is able to recover $v_c$ with an average bias below $\lesssim10\%$ across the majority of radius bins.}
    \label{fig:kratos-vcirc}
\end{figure*}

Upon calculating the best fit scale radius for each galaxy, we then compute the moments of the velocity, calculating the mean and dispersion of $v_{R}$ and $v_{\phi}$ in bins of radius (using all star particles) spanning from $R'=0$ to $R'=8$ kpc (the radius range comprising the discs of these galaxies). Using these values and Equation~\ref{eq:circvel_2}, we then compute the circular velocity values as a function of radius. The $v_c$ values for each galaxy are contrasted with their true $v_c$ values computed using the enclosed mass (namely, Equation~\ref{eq:mass}, using now the star and dark matter particles) in Fig~\ref{fig:kratos-vcirc}; in the right panel we also show the resulting average bias across all three simulations in $v_c$ (i.e., measured minus true). 

Surprisingly, our Jeans method is able to recover the circular velocity curve of the disc in LMC-mass galaxies within a $<10\%$ bias for galactocentric radii where the disc is present and not highly warped (like the LMC for $R'\lesssim7$ kpc). This is the case when the system is in equilibrium (K1), when the system is is disequilibrium from interactions from the SMC (K20) or interactions with the SMC and the MW halo (K27), or when the system has a strong bar (K1 and K20). However, we note that there are some radius regimes where the method shows larger bias ($\lesssim -15\%$), for example in the innermost regions where the bar clearly dominates; interestingly, the largest bias in these innermost regions caused by the bar appears in K1, a system in isolation with no dynamical disequilibrium pertubations from interactions with the SMC or MW. 

The tests performed on the KRATOS simulations support the notion that the Jeans equation for disc galaxies can recover the circular velocity curve of LMC-mass systems with moderate levels of dynamical disequilibrium even when that system is not axisymmetric, with an average bias below $10\%$; this bias becomes smaller when $v_c$ is estimated within a galactocentric regime where the bar is non-dominant. Via Equation~\ref{eq:mass}, this leads to an average bias of $10$--$20\%$ bias in our total enclosed mass estimates.

\subsection{The LMC's circular velocity curve, radial acceleration profile, and total enclosed mass}
\label{sec:vc}
\begin{figure*}
    \centering
    \includegraphics[width=\textwidth]{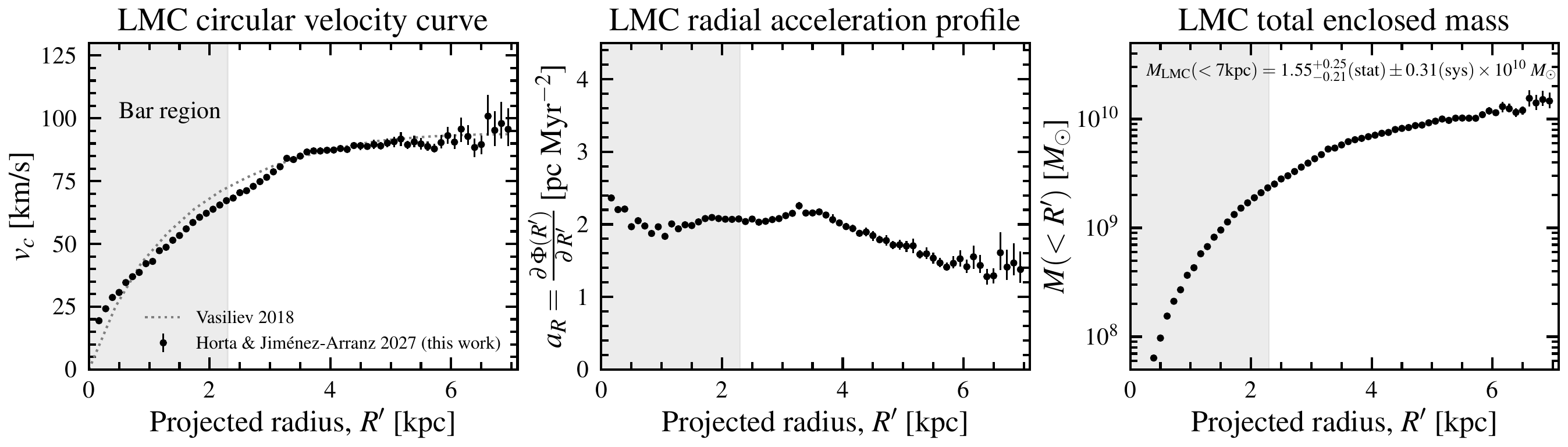}
    \caption{\textbf{The LMC's circular velocity (left), radial acceleration (centre), and enclosed mass (right) profiles}. Measurement uncertainties are determined by combining two values: 1) the [$16,50,84$]$^{\rm th}$ percentiles of the moments of the velocity, computed from $200$ bootstraps with replacement from random permutations of LMC stars; 2) an additional $10\%$($20\%$) systematic bias that we include on $v_c$($a_R/M(<R)$) given the results from Fig~\ref{fig:kratos-vcirc}. See text in Section~\ref{sec:vc} for further details.}
    \label{fig:lmc-vcirc}
\end{figure*}

The left panel of Figure~\ref{fig:lmc-vcirc} shows the circular velocity curve measurements we infer for the LMC given Eq~\ref{eq:circvel_2} (black points); we also show as a dotted line the model estimates from \citet{Vasiliev2018}, and demark the approximate bar dominated region as a shaded gray area. The statistical uncertainties of these $v_c$ measurements are determined by bootstrapping with replacement random permutations of LMC stars $N=200$ times and then taking the [$16,50,84$]$^{\rm th}$ percentiles of the moments of the velocity; to this uncertainty, we also include a $10\%$ systematic uncertainty, based on the results from Section~\ref{sec:kratos} and Figure~\ref{fig:kratos-vcirc}. Overall, our measurements agree remarkably well with the estimates from \citet{Vasiliev2018}, reaching a maximum $v_c\approx95$ km s$^{-1}$ at $R'\approx5$ kpc.

The middle panel of Figure~\ref{fig:lmc-vcirc} shows the radial acceleration profile, computed using the $v_c$ values and Equation~\ref{eq:acceleration}. Here, we have included a $20\%$ systematic uncertainty to our statistical uncertainty determined via bootstrapping. Interestingly, the $a_R$ measurements appear flat at $a_R\approx2$ pc Myr$^{-2}$ from the inner LMC until $R'\approx3.5$ kpc. After this radius, the values decrease linearly, reaching a value of $a_R\approx1.4$ pc Myr$^{-2}$ at $R'\approx6$ kpc. The constant value in the inner regions of the LMC implies a steeply rising circular velocity curve and high amounts of enclosed mass, likely due to the dominant LMC bar; the linearly decreasing $a_R$ values in the outer LMC indicate a constant circular velocity curve.

Finally, in the right panel we show the total enclosed mass distribution computed using Equation~\ref{eq:mass}; the total mass within $7$ kpc we estimate for the LMC is $M_{\rm LMC}(R'<7\, \rm kpc) = 1.55^{+0.25}_{-0.23}(\rm stat)\pm0.31(\rm sys)\times10^{10}\,M_{\odot}$. For the $M(<R')$ measurements, we have included an additional $20\%$ systematic uncertainty to our statistical uncertainty determined via bootstrapping.

\subsection{The LMC's stellar, dark matter, and gas mass profiles}
\label{sec:results_mass}

In this Section we use set out to decompose the stellar, dark matter, and gas components of the circular velocity profile in the LMC, and from that infer a fractional enclosed mass from each component. Following the formulism from \citet{Freeman1970}, for an exponential razor-thin disc, Poisson's equation can be solved via Hankel (Bessel) transforms. At the disc midplane, the gravitational potential is
\begin{equation}
\Phi_{\star}(R',0) = -2\pi G\int_{0}^{\infty}\tilde{\Sigma}(k)J_0(kR')dk,    
\end{equation}
where $\tilde{\Sigma}(k)$ is the Hankel transform of $\Sigma_\star(R')$, such that
\begin{equation}
    \tilde{\Sigma}(k) = \frac{\Sigma_0\,R_{d,\star}^2}{(1+k^2R^2_{d,\star})^{3/2}}
\end{equation}
and $\Sigma_0 = \frac{M_{\star}}{2\pi\,R_{d,\star}^2}$; here $R_{d,\star}$ is the scale length of the disc. Differentiating $\Phi_{\star}(R',0)$ w.r.t. $R$ using $\frac{d}{dR'}J_0(kR')=-kJ_1(kR')$ yields
\begin{equation}
    v_{c,\star}^2(R') = GM_{\star}R\int_0^\infty\frac{kJ_1(kR)}{(1+k^2R_{d,\star}^2)^{3/2}}dk.
\end{equation}
Substituting $u=kR_{d,\star}$, and letting $y_\star = R'/2R_{d,\star}$ and $a=2y_\star$ yields: 
\begin{equation}
\label{eq:bessel}
v_{c,\star}^2(R) = \frac{2GM_{\star}}{R_{d,\star}}y_{\star}^2[I_0(y_{\star})K_0(y_\star) - I_1(y_{\star})K_1(y_\star)],
\end{equation}
where $I_0$ and $K_0$ are modified Bessel functions of the first and second kind of order $0$ (evaluated at $y_\star = R' / (2 R_{d,\star})$), and $I_1$ and $K_1$ are of order $1$. Since $I_0(y)$ grows exponentially while $K_0(y)$ decays exponentially, their product $I_0(y)K_0(y)$ stays well-behaved across all radii; this allows for $v_{c,\star}(R')$ to rise linearly with $R'$ near the centre and to follow a Keplerian-like falloff towards larger radii. In practice, we compute $I_0$, $K_0$, $I_1$ and $K_1$ at $y_{\star}=R'/2R_{d,\star}$ using \texttt{scipy.special}'s \texttt{i0,i1,k0,k1} functions.

We assume a total disc mass of the LMC of $\approx2.2\times10^9\,M_{\odot}$, computed by subtracting the assumed total LMC gas mass \citep[$\approx0.5\times10^9\,M_{\odot}$;][]{Kim1998} from the total LMC visible disc mass \citep[$\approx2.7\times10^9\,M_{\odot}$;][]{vdm02}. Using Equation~\ref{eq:bessel} and these assumed total mass values, we then compute the stellar circular velocity curve, $v_{c,\star}$, as a function of projected radius in the LMC using our fitted scale radius valur of $R_d=1.40$. We then subtract $v_{c,\star}$, and the gas circular velocity curve from Fig\,6 in \citet{Kim1998} to our total $v_c$ estimate from the left panel of Fig~\ref{fig:lmc-vcirc} to determine the contribution from dark matter.

\begin{figure*}
    \centering
    \includegraphics[width=\textwidth]{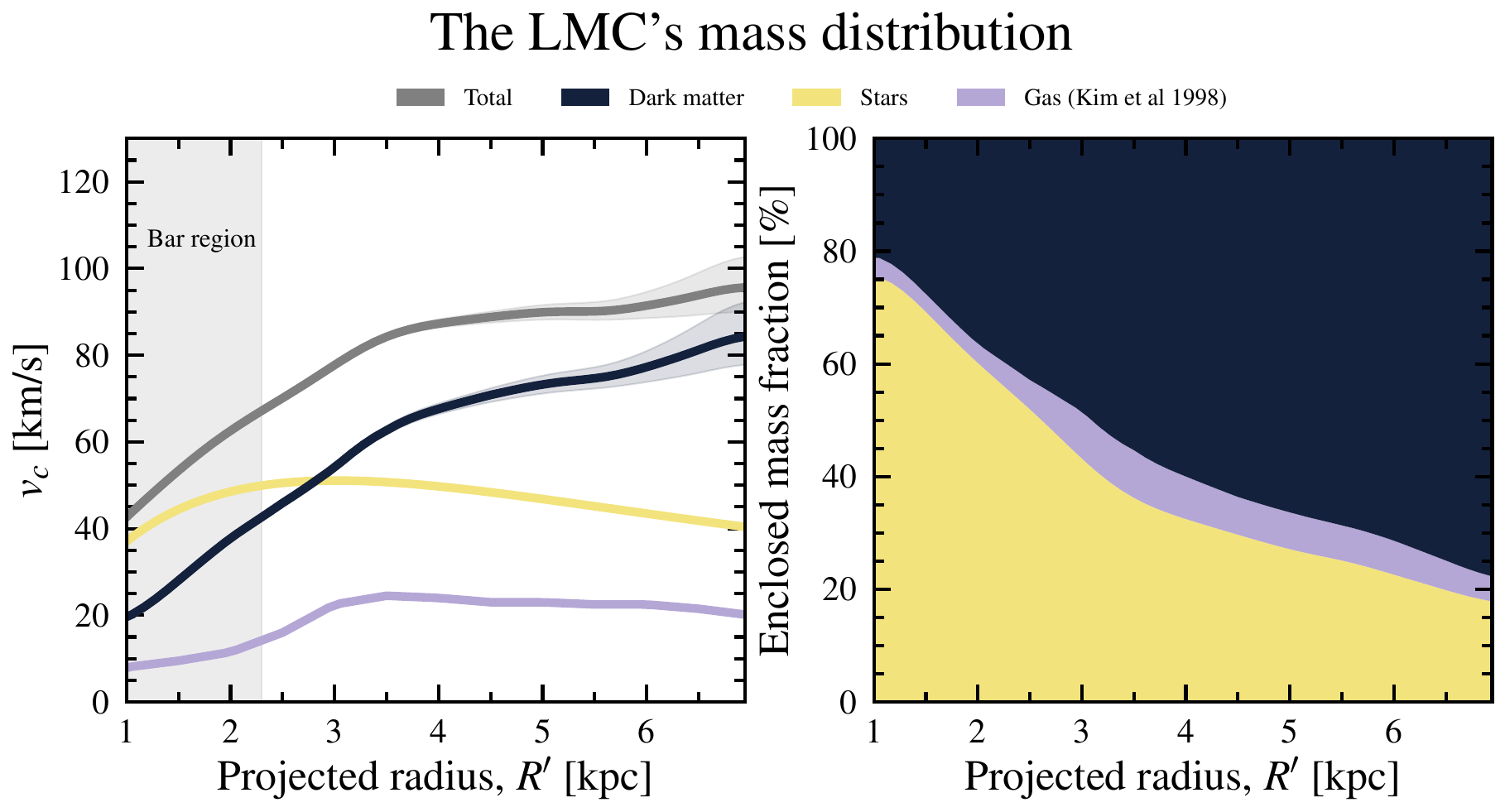}
    \caption{\textbf{Mass decomposition in the LMC}. \textit{Left}: the circular velocity curves for stars (yellow), dark matter (black), gas (purple), and the total (same as the left panel of Fig~\ref{fig:lmc-vcirc}). \textit{Right}: Enclosed mass fraction as a function of radius for stars, dark matter, and gas. For both these diagrams, we restrict our analysis to $1<R'<7$ kpc, since the innermost regions are affected in large amounts by the non-circular motions and structural complexities of the LMC's central bar region ($R' \lesssim 2.3\text{ kpc}$; \citealp[]{jimenez-arranz24a}), where we find that a simple axisymmetric razor-thin disc approximation is not reliable. At $R'\approx3.5$ kpc is where dark matter begins to dominate the mass budget in the LMC; within this radius it is dominated by baryons, primarily from stars. See text in Section~\ref{sec:results_mass} for further details.}
    \label{fig:mass_distr}
\end{figure*}

The left panel of Fig~\ref{fig:mass_distr} shows the resulting circular velocity curves we determine for the LMC stars (yellow) and dark matter (black), including the gas values from \citet{Kim1998}. The right panel of Fig~\ref{fig:mass_distr} shows the fractional mass contribution of stars, dark matter, and gas as a function of de-projected radius, computed using the total mass estimates from the right panel of Fig~\ref{fig:lmc-vcirc}. For both these diagrams, we restrict our analysis to $1<R'<7$ kpc, since the innermost regions are affected in large amounts by the non-circular motions and structural complexities of the LMC's central bar region ($R' \lesssim 2.3\text{ kpc}$), where we find that a simple axisymmetric razor-thin disc approximation is not reliable.

Starting from $R'=1$ kpc, we find that the majority of the mass is constituted by stars ($\approx75\%$), followed by dark matter ($\approx20\%$) and gas ($\approx5\%$). This star mass fraction then drops linearly (as expected) with increasing $R'$, reaching a value of $\approx17\%$ at $R'=7$; at this radius, gas only amounts to $\approx5\%$, and the resulting $\approx78\%$ is contributed by dark matter. Interestingly, the radius at which dark matter begins to dominate (i.e., reaches $>50\%$) is $R'\approx3.5$ kpc, the radius at which we found that $a_R$ changes from being approximately flat and begins to decrease in magnitude (middle panel of Fig~\ref{fig:lmc-vcirc}).

\subsection{The LMC's in-plane orbital frequencies}
\label{sec:frequencies}

\begin{figure}
    \centering
    \includegraphics[width=\columnwidth]{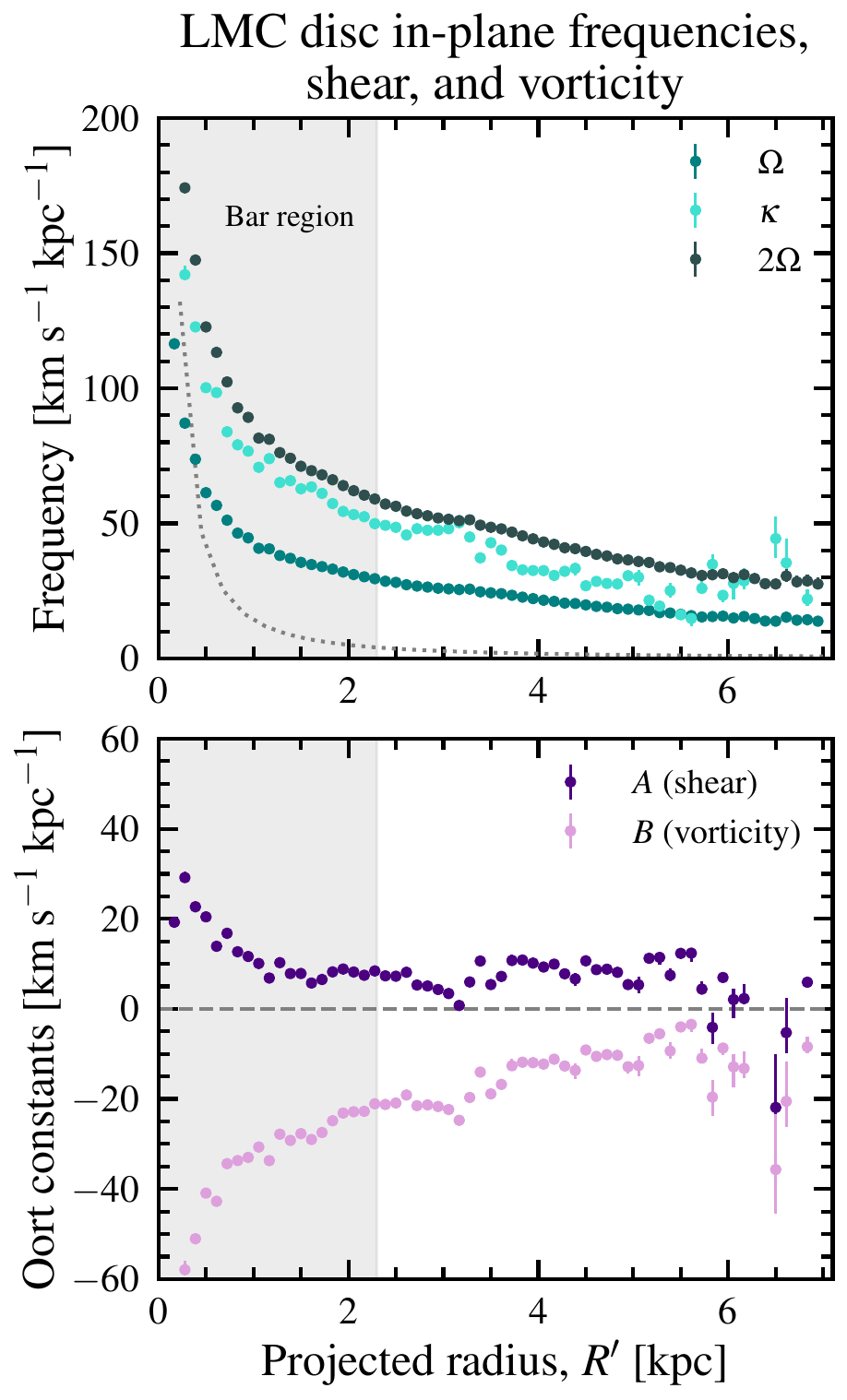}
    \caption{\textbf{LMC in-plane orbital frequencies}.  \textit{Top}: Profiles of azimuthal, $\Omega$, and radial, $\kappa$, orbital frequencies; in an axisymmetric distribution, the decrease of the azimuthal and epicyclic frequencies with radius would never decline faster than the Kepler falloff (dotted line), that would yield $\kappa=\Omega$. The value of $\kappa$ sits between $\Omega \leq\kappa\leq2\Omega$, as expected for stars in a disc with near circular orbits. However, at the outermost radii, our measurements of $\kappa$ seem to be less reliable and scatter around the $\Omega$ to $2\Omega$ values; this is likely due larger levels of disequilibrium in the outer LMC disc. \textit{Bottom}: Measurements of the dynamical shear, $A$, and vorticity, $B$, in the inner LMC disc. The amount of shear appears to be small and constant across radius. Conversely, the amount of vorticity is larger in the inner bar-dominated regions, but appears small in the outer LMC disc.}
    \label{fig:freq}
\end{figure}

Fig~\ref{fig:freq} shows the resulting in-plane azimuthal, $\Omega$, and radial, $\kappa$, orbital frequencies (top), as well as the amount of shear, $A$, and vorticity, $B$, in the LMC disc (bottom); these values are determined using our measurements of $v_c$ (see Section~\ref{sec:modelling_assumptions_equations}), and include a $10\%$ systematic uncertainty in addition to the statistical uncertainty from the bootstrap resampling. 

Focusing on the top panel first, we see that both $\Omega$ and $\kappa$ decrease with increasing $R'$, starting at a value of $\Omega\approx45$ km s$^{-1}$ kpc$^{-1}$ and $\kappa\approx80$ km s$^{-1}$ kpc$^{-1}$ at $R'\approx1$ kpc and dropping to $\Omega\approx15$ km s$^{-1}$ kpc$^{-1}$ and $\kappa\approx20$ km s$^{-1}$ kpc$^{-1}$ at $R'\approx6$ kpc; the decrease in $\Omega$ with radius is not as steep as that of a Keplerian fall-off (dotted line), that would yield $\Omega=\kappa$. Interestingly, for radii lower than $R'\lesssim5$ kpc, the value of $\kappa$ sits between $\Omega \leq\kappa\leq2\Omega$, as expected for stars in a disc with near circular orbits. However, at the outermost radii, our measurements of $\kappa$ seem to be less reliable and scatter around the $\Omega$ to $2\Omega$ values; this is likely due larger levels of disequilibrium in the outer LMC disc.

The bottom panel of Fig~\ref{fig:freq} shows measurements of the dynamical shear, $A$, and vorticity, $B$, in the inner LMC disc. 
Across all radii, $A$ appears to be relatively flat, dropping from a value of $A\approx10$ km s$^{-1}$ kpc$^{-1}$ at $R'\approx1$ kpc to $A\approx5$ km s$^{-1}$ kpc$^{-1}$ at $R'\approx6$ kpc. Conversely, in the inner bar dominated regions, $B$ appears to be larger, reaching a value of $\approx-35$ km s$^{-1}$ kpc$^{-1}$ at $R'\approx1$ kpc; at larger radii this value drops to $B\approx-10$ km s$^{-1}$ kpc$^{-1}$. 

\section{Discussion}
\label{sec:discussion}

\subsection{LMC density profile}
In Section~\ref{sec:disc_fit} we have set out to model the density profile of the LMC disc using an exponential profile. To do so, we have constructed a model to account for the spatial selection function (Section~\ref{sec:selection_function}). Applying this model to the LMC $v_{\rm LOS}$ data results in an LMC disc that is well fit by an exponential profile with a scale radius of $R_d=1.40\pm0.01$ kpc (Fig~\ref{fig:corner}), that is slightly flattened ($q=0.87\pm0.01$) and rotated ($\phi\approx71\pm0.6^{\circ}$, defined as an angle going anti-clockwise from $6$ o'clock). The resulting model parameters we determine are in broad agreement with the literature. For example, our scale radius value is in line with previous values \citep[$R_d\approx1.3-1.7\,\rm kpc$; e.g.,][]{vandermarel01, choi2018b, rathore25}; similarly, the resulting centroid position we determine $(x_0,y_0) = (-0.01\pm0.01, 0.12\pm0.01)\,\rm kpc$ is close to the assumed value from \citet{OJA2026}.

\subsection{LMC's circular velocity and internal dynamics}
Early work modelling the velocities of field stars \citep{Kunkel1997, Alves2000, vdm02, vandermarel&kallivayalil2014}, H\textsc{i} gas \citep{Kim1998}, or LMC globular clusters \citep{Schommer1992} indicated that the LMC reached a peak rotation curve value of $V\approx50$--$60$ km s$^{-1}$. Since then, the advent of more detailed proper motions measurements delivered by \textsl{HST} and \textsl{Gaia} have provided an updated measurement \citep[][]{Piatek2008,vdm16, wan20}, with a maximum value of the circular velocity curve closer to $v_{c,\rm max}\approx90$ km s$^{-1}$ \citep{Vasiliev2018, kacharov24}. 

Our measurements of $v_c$ (Fig~\ref{fig:lmc-vcirc}) are in good agreement with these latest measurements despite being derived using slightly different methods. For example, the recent LMC circular velocity measurements from \citet{Vasiliev2018} and \citet{kacharov24} were determined assuming a 2D forward-modelling framework built for unresolved galaxies (namely, \citealp[JAM:][]{cappellari2015generalsphericalanisotropicjeans}). While in practice both methods require solving the steady-state axisymmetric Jeans equations for a disc galaxy, JAM also requires a parameterised potential model, and aims to fit the projected second velocity moment using unresolved measurements; conversely, our method models de-projected in-plane velocity components for individual resolved stars assuming a selection function exponential density profile of the LMC disc, and thus does not require a parameterisation of the potential (more analogous to recipes used in the MW solar neighbourhood). This difference is why the profile from \citet{Vasiliev2018} (dotted line in the left panel of Fig~\ref{fig:lmc-vcirc}) appears smooth when compared to our binned measurements. As a result, our method is more sensitive to dynamical disequilibrium effects, which leads to the small kinks seen in our profile. For example, at the projected radius value where the LMC bar ends, we see a small decrease in $v_c$ when compared to \citet{Vasiliev2018}; this also occurs at $R'\approx6$ kpc.

In Section~\ref{sec:kratos} we have assessed the accuracy of our method by testing it on a range of LMC-like models with different levels of disequilibrium, finding that on average we can recover the circular velocity curve with an average bias of up to $\approx5$--$10\%$; based on these results, we have added a $10\%$ systematic uncertainty to our $v_c$ measurements, and propagated a $20\%$ uncertainty on our enclosed mass estimates. Based on this method and our inferred $v_c$ values, we have determined measurements of the radial acceleration (middle panel of Fig~\ref{fig:lmc-vcirc}) and in-plane orbital frequencies (top panel of Fig~\ref{fig:freq}). Doing so has led to some interesting conclusions. For example, the profile of the radial acceleration appears flat out to a radius of $R'\approx3.5$ kpc, after which presents an inflexion point and a linearly declining trend with decreasing $R'$. The constant value in the inner regions of the LMC implies a steeply rising circular velocity curve and high amounts of enclosed mass, likely due to the dominant LMC bar. After this $R'\approx3.5$ kpc radius, the linearly decreasing $a_R$ profile indicates a constant circular velocity curve, as expected for an exponential disc. Moreover, the trend of radial (epicyclic) frequency $\kappa$ appears to sit between $\Omega$ and $2\Omega$, and both $\Omega$ and $\kappa$ decline in magnitude with increasing $R'$, as expected for a galaxy whose circular velocity curve is rising or only moderately flat rather than a solid-body ($\kappa=2\Omega$) or Keplerian ($\kappa=\Omega$). Furthermore, based on these in-plane orbital frequency measurements, we have determined the kinematic shear and vorticity in the LMC disc (bottom panel of Fig~\ref{fig:freq}); it appears that the amount of vorticity (i.e., the amount of instantaneous angular spin of the velocity field in the disc plane) is higher in the inner LMC where the bar dominates, but becomes weak towards larger radii. Conversely, the amount of shear appears relatively low and flat across the LMC disc. 

Overall, the dynamical measurements we determine for the LMC indicate that the LMC is strongly rotating in the inner bar-dominated regions, and transitions from a rapidly spinning inner region into a flatter, less sheared outer disc at $R'\gtrsim3.5$ kpc, where dark matter appears to dominate the mass budget (Fig~\ref{fig:mass_distr}); within this outer disc region, there are clear ripples in our dynamical profiles that are indicative of departures from axisymmetry due to dynamical perturbations (e.g., spiral arms, resonances, or tidal perturbations).

\subsection{The LMC's enclosed mass profile}

Using our $v_c$ measurements, we have estimated a total enclosed mass profile within $R'<7$ kpc of the LMC centre (right panel of Fig~\ref{fig:lmc-vcirc}). Our measurements yield a total mass of the LMC of $M(<7\rm kpc) = 1.55^{+0.25}_{-0.21}(\rm stat)\pm0.31(\rm sys)\times 10^{10}\,M_{\odot}$. This value is in agreement with the recent estimate from \citet{kacharov24}, and falls in line with previous enclosed mass estimates of the LMC using similar or alternate methods \citep[e.g.,][]{vdm02, koposov23, Watkins2024}. 

Using these values, the formulation described in Section~\ref{sec:results_mass}, and estimates from the literature for the total mass in stars and gas ($M_{\star}\approx2.2\times10^9\,M_{\odot}$ and $M_{\rm gas}\approx0.5\times10^9\,M_{\odot}$: \citealp{Kim1998, vdm02}), we have decomposed the LMC's circular velocity curve into contributions from stars, gas, and dark matter within the inner $1<R'<7$ kpc (Fig~\ref{fig:mass_distr}). Overall, we find that baryons dominate the mass budget within a radius of $R'\lesssim3.5$ kpc, the radius at which we find a flattening in $v_c$ and an inflexion point in the $a_R$ profile (Fig~\ref{fig:lmc-vcirc}); the majority of the baryonic mass in this radial region is in the form of stars ($\approx50-80\%$ of the total mass), and depends strongly on radius. The contribution from gas is low across all radii ($\lesssim5\%$). At $R'\approx3.5$ kpc and beyond is where we find dark matter dominates the mass budget, reaching over $3/4$ths of the total mass budget ($\approx78\%$) at $R'=7$ kpc.

\subsection{Limitations in our method: effects of dynamical disequilibrium}
\label{sec:disc_limitations}
Our measurements of the circular velocity profile, enclosed mass, and dynamical diagnostics (Fig~\ref{fig:lmc-vcirc}-Fig~\ref{fig:mass_distr}) rely on a methodology that uses simplifying assumptions of approximate dynamical equilibrium, axisymmetry, and fixed disc geometry. While such assumptions are commonly used, they are for obvious reasons incorrect. In reality, the LMC is a system in dynamical disequilibrium due to interactions with the MW and its companion SMC, and thus is subject to tidal perturbations and pericentre encounters; the LMC also hosts a prominent bar, and thus is subject to internal non-axisymmetric structure. All of these effects can introduce dynamical equilibrium departures and structural asymmetries that cause the observed velocities to deviate from purely circular orbits in a static potential. While we have tried to mitigate this by restricting our sample to a spatial regime where stars orbit close to the disc plane ($R'<7$ kpc; \citealp[]{Oden2026}), and have verified our method using numerical simulations of LMC-like systems in various states of dynamical disequilibrium, our measurements are still subject to this bias (that we attempt to quantify in Fig~\ref{fig:kratos-vcirc}).

In the inner regions of the LMC, its bar drives non-circular streaming and elongated orbits; this is reflected in the large excursions of the kinematic shear and vorticity measurements within $R'\lesssim2.3$ kpc (Fig~\ref{fig:freq}). Such effects can also induce kinks and wiggles in the profiles of the in-plane orbital frequencies. We find subtle evidence of such features in our results. While such features can be manifested in the radial profiles, the overall measurement and inference appears to not be affected by the exclusion of bar modelling \citep{kacharov24}.

Lastly, because we infer the dark matter contribution as a residual ($v_{c,\mathrm{DM}}^2 = v_{c,\mathrm{tot}}^2 - v_{c,\star}^2 - v_{c,\mathrm{gas}}^2$ and $M_{\mathrm{DM}}$ from the enclosed mass budget), any bias in our measured $v_{c,\mathrm{tot}}$ profile caused by departures from our equilibrium and axisymmetry assumptions, as well as uncertainties in the assumed total stellar and gas disc masses, will propagate directly into our derived dark matter profile and enclosed mass fractions.

\section{Conclusions}
\label{sec:conclusions}
Using a sample of $>200,000$ LMC stars with 5D kinematics, we have determined measurements of the circular velocity and enclosed mass profile of the LMC within $R'\leq7$ kpc. To do so, we have modelled the density profile of the LMC using an exponential disc accounting for the \gaia (spatial) selection function. Using a methodology that is based on the Jeans equations, that has been verified using LMC-like $N$-body simulations, we have determined measurements of the circular velocity, curve, radial acceleration, enclosed mass, in-plane orbital frequencies, and amount of kinematic shear and vorticity in the LMC disc. Using our exponential profile fit and mass estimates for the total visible mass in the LMC, we have then decomposed the total enclosed mass withing $R'\leq7$ kpc into contributions from baryons (stars $+$ gas) and dark matter as a function of de-projected radius. Our main take-aways can be summarised as follows:
\begin{itemize}
    \item The LMC can be well modelled by an exponential disc profile with a scale radius of $R_d=1.40\pm0.01$ kpc (Fig~\ref{fig:corner}); this density distribution favours a disc that is slightly flattened in de-projected coordinates ($q=0.87\pm0.01$) and is rotated ($\phi\approx71^{\circ}$) anti-clockwise from a vector pointing south in Fig~\ref{fig:data}.
    \item When testing our Jeans modelling framework on a range of controlled $N$-body LMC-like simulations from the KRATOS suite, we have found that we can robustly estimate the circular velocity profile to within an average $<10\%$ bias in bins of de-projected radius (Fig~\ref{fig:kratos-vcirc}). This leads to a maximum $20\%$ systematic uncertainty in our enclosed mass estimates.
    \item Applying our method to the \gaia DR4 LMC sample and using per-star in-plane velocity measurements leads to a circular velocity profile that reaches a maximum value of $v_c\approx90$ km s$^{-1}$ at $R'\approx3.5$ kpc (Fig~\ref{fig:lmc-vcirc}); the $v_c$ profile we determine closely matches previous estimates from \citet{Vasiliev2018} using a different method with previous \gaia data. 
    \item Using the $v_c$ measurements from Fig~\ref{fig:lmc-vcirc} we estimate a total enclosed mass of $M(<7\rm kpc) = 1.55^{+0.25}_{-0.21}(\rm stat)\pm0.31(\rm sys)\times10^{10}\,M_{\odot}$.
    \item Using the methodology from \citet{Freeman1970} and taking the $v_c$ gas values from \citet{Kim1998}, we decompose the enclosed mass into contributions from stars, gas, and dark matter (Fig~\ref{fig:mass_distr}). Doing so allows us to estimate the mass fraction of stars, gas, and dark matter as a function of de-projected radius for $R'<7$ kpc. We find that within $R'<3.5$ kpc, the majority of the mass in the LMC is contributed by baryons ($\approx50$--$80\%$ from stars, and $\approx5\%$ from gas). At $R'\approx3.5$ kpc and beyond, the mass budget switches from being baryon dominated to being dark matter dominated, reaching  $\approx3/4$ ($\approx78\%$) of the total mass budget at $R'=7$ kpc.
    \item For the first time, under our modelling assumptions, we are able to estimate the radial acceleration ($a_R$; Fig~\ref{fig:lmc-vcirc}), in-plane orbital frequencies ($\Omega$,$\kappa$), and kinematic shear, $A$, and kinematic vorticity, $B$ (Fig~\ref{fig:freq}). These measurements lead to some interesting conclusions: $i$) within $R'\lesssim3,5$ kpc, where the enclosed stellar mass is dominated by baryons (predominantly stars), $a_R$ appears constant at a value of $a_R\approx2$ pc Myr$^{-2}$; beyond this radius, it linearly declines; $ii$) the profiles of $\Omega$ and $\kappa$ decrease with increasing $R'$ but not as fast as that expected for a Keplerian fall-off, with $\kappa$ sitting primarily between $\Omega$ and $2\Omega$; $iii$) the amount of kinematic shear appears roughly constant at $A\approx10$ km s$^{-1}$ kpc$^{-1}$ for $R'>1$ kpc, but increases in the innermost disc. Conversely, the amount of kinematic vorticity appears larger across all radii, starting from a maximum of $B\approx-40$ km s$^{-1}$ kpc$^{-1}$ at $R'<1$ and decreasing linearly to a value of $B\approx-10$ km s$^{-1}$ kpc$^{-1}$ at $R'<6$.
\end{itemize}

The exquisite resolved stellar kinematic measurements the \gaia DR4 data release has provided for vast samples of LMC stars has opened a window into applying galaxy dynamics recipes once only afforded for stars in the Solar MW volume to external galaxies. When contrasted with MW measurements, the ability to perform these measurements across the full extent of the LMC provides a more robust inference of its orbital structure, from which detailed measurements of its fundamental properties (like enclosed mass) can be determined. Here, we have applied a method that requires strong assumptions of equilibrium and axisymmetry to model the dynamical state of the LMC; while these assumptions are obviously wrong (Fig~\ref{fig:data}), tests on numerical simulations show that it appears to provide a relatively robust estimate of the enclosed mass profile. However, future work modelling the dynamics and mass distribution of the LMC could include more developed galaxy dynamics recipes, such as time-evolving potentials or the inclusion of dynamical disequilibrium effects, to account for the shortcomings of the assumptions of axisymmetry or steady-state \citep[e.g.,][]{Clutton1973, Hernquist1992, Weinberg1999}; for example, using the new \texttt{EXP} code \citep{Petersen2022}. Along those lines, due to the difficulty of resolving individual distances for stars in the LMC, in this work (and many others), we have resorted to assuming that all LMC stars lie in a thin sheet around $z'=0$. This is of course not true and is a crude approximation. The inclusion of individual distances of stars, perhaps using large samples of well-known standard candles \citep[e.g., red clump stars;][]{Oden2026}, in future work would alleviate the need to imply strong assumptions about the symmetry of the LMC disc, or could account for effects from strong disequilibrium features (e.g., the warp and interaction with the SMC), allowing for a determination of the enclosed mass to larger radii.

\section*{acknowledgements}
The authors thank Jorge Peñarrubia for helpful discussions. DH thanks Sue, Alex, and Debra for their support. DH is supported by the UKRI Science and Technology Facilities Council under project 101148371 as a Marie Skłodowska-Curie Research Fellowship. OJA acknowledges funding from ``Swedish National Space Agency 2023-00154 David Hobbs The GaiaNIR Mission'' and ``Swedish National Space Agency 2023-00137 David Hobbs The Extended Gaia Mission''. This work has made use of data from the European Space Agency (ESA) mission {\it Gaia} (\url{https://www.cosmos.esa.int/gaia}), processed by the {\it Gaia} Data Processing and Analysis Consortium (DPAC, \url{https://www.cosmos.esa.int/web/gaia/dpac/consortium}). Funding for the DPAC has been provided by national institutions, in particular the institutions participating in the {\it Gaia} Multilateral Agreement. \\
\textit{LLM disclosure statement}: We used Claude and Gemini to review the text of this draft and suggest corrections to grammar and spelling, but not to generate text. We also used Gemini with highly supervised engagement to help in the development of the software used in the paper.

\section*{Data availability}
\gaia DR4 is publicly available and can be obtained via the \gaia Archive (\url{https://gea.esac.esa.int/archive/}). 

\section*{Software}
\texttt{NumPy}: \citet{numpy}; \texttt{matplotlib}: \citet{Hunter:2007}; \texttt{scipy}: \citep{scipy}; \texttt{astropy}: \citep{astropy2022}; \texttt{sklearn}: \citep{scikit-learn}; \texttt{cmasher}: \citep{van_der_velden_cmasher_2020}; \texttt{NumPyro}: \citet{Numpyro}; \texttt{JAX}: \citet{jax2018github}; \texttt{pandas} \citep{pandas...paper, pandas...software}.

% \textit{Software:}
% \textsc{cmasher} \citep{cmasher},
% \textsc{ipython} \citep{ipython},
% \textsc{jupyter} \citep{jupyter},
% \textsc{matplotlib} \citep{matplotlib},
% \textsc{numpy} \citep{numpy},
% \textsc{Scikit-learn} \citep{sklearn},



\bibliographystyle{mnras}
\bibliography{refs} % if your bibtex file is called example.bib

%\begin{thebibliography}{99}
%\end{thebibliography}

%%%%%%%%%%%%%%%%%%%%%%%%%%%%%%%%%%%%%%%%%%%%%%%%%%

%%%%%%%%%%%%%%%%% APPENDICES %%%%%%%%%%%%%%%%%%%%%

\appendix

\section{Testing the accuracy of the LMC $\MakeLowercase{v}_{\mathrm{LOS}}$ selection function in \gaia DR4}
\label{app_selectionfunction}

\begin{figure}
    \centering
    \includegraphics[width=\columnwidth]{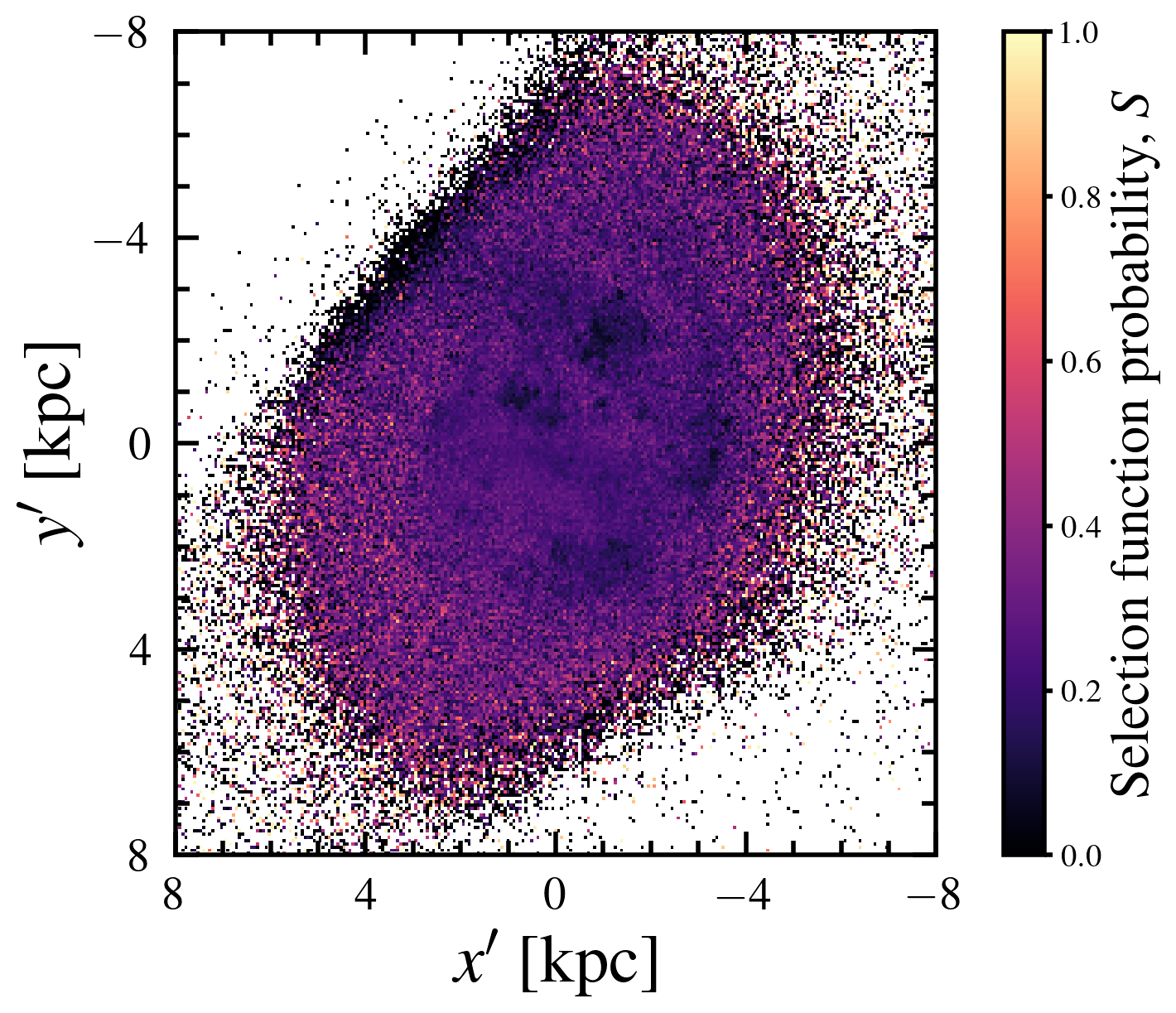}
    \caption{\textbf{The \gaia LMC selection function for stars with line-of-sight velocities.} Same as the top panel of Fig~\ref{fig:data}, but now pixelated and coloured by the mean value of the selection function, $S$. A high value of $S$ implies a large likelihood of observing stars in that spatial region with $v_{\rm LOS}$ measurements.}
    \label{fig:SF}
\end{figure}

Fig~\ref{fig:SF} shows the de-projected distribution of LMC stars with $G<17.65$, pixelated and coloured by the average selection function value, $S$, for all stars in each pixel. Overall, the value of $S$ (namely, the fraction of stars in a given bin of sky position, magnitude, and colour) is small for the $v_{\mathrm{LOS}}$ sample, as expected.

\begin{figure*}
    \centering
    \includegraphics[width=\textwidth]{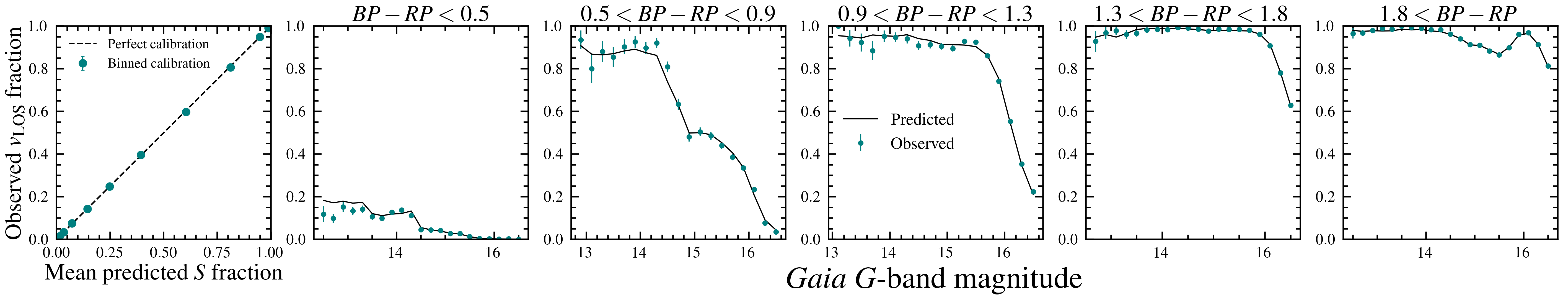}
    \caption{\textbf{Tests to ensure accuracy of our selection function model.} \textit{Left}: comparison of the observed fraction of stars with a $v_\mathrm{LOS}$ measurement to the mean predicted $S$; for a well-calibrated model these agree. \textit{Right}: comparison of the observed fraction of stars with $v_{\mathrm{LOS}}$ within a given bin of colour at a given magnitude with the recovered (predicted) fraction. These results highlight that our selection function model is accurate.}
    \label{fig:SF2}
\end{figure*}

To assess the reliability of our selection function model, we perform two independent tests. First, we split stars into ten bins of predicted $S$ (width 0.1) and compare, in each bin, the observed fraction of stars with a $v_\mathrm{LOS}$ measurement to the mean predicted $S$; for a well-calibrated model these agree (e.g. $\approx30\%$ of stars with $S\approx0.3$ should have a measurement). We perform this test across $10$ bins with $S$ values from $0$ to $1$. The left panel of Fig~\ref{fig:SF2} shows the results from this test across all bins, and confirms that our predicted fraction matches the observed fraction to within $<0.003$, indicating that our model is well calibrated. 

Second, in bins of $BP-RP$ colour, we compare the observed fraction of stars with $v_{\mathrm{LOS}}$ within a given bin of colour at a given magnitude with the recovered (predicted) fraction; this is shown in the following five panels of Fig~\ref{fig:SF2}. A well calibrated model will predict the correct amount of stars with $v_{\mathrm{LOS}}$ measurements across colour and magnitude.

Overall, our model is able to recover well the fraction of stars with $v_{\mathrm{LOS}}$ measurements; this is also the case when binning in magnitude and colour. We also tested the recovered fraction of stars as a function of de-projected coordinates, finding that overall the residuals are low ($<1\sigma$); we do note a streak of higher residuals ($\approx3\sigma$) for a narrow subset of stars in the northern spiral arm region. We have tested to ensure that this does not affect our modelling results, finding that it does not alter the exponential fit performed in Section~\ref{sec:dens_modelling}.

\bsp	% typesetting comment
\label{lastpage}
\end{document}